\documentclass[pra,aps,twocolumn,superscriptaddress,nobibnotes,nofootinbib,longbibliography]{revtex4-2}

\usepackage{amsmath}  \usepackage{amssymb}  \usepackage{amsfonts}  \usepackage{bm}  \usepackage{bbm}   \usepackage{bbold}  \usepackage{braket}  \usepackage{comment}  \usepackage{dcolumn}  \usepackage{enumerate}  \usepackage{gensymb}  \usepackage{graphicx}  \usepackage{indentfirst}  \usepackage{lmodern}  \usepackage{mathrsfs}  \usepackage{mathtools}  \usepackage{soul}  \usepackage{xcolor}
\usepackage{float} 
\usepackage[colorlinks=true,linkcolor=blue,citecolor=blue,urlcolor=blue]{hyperref}  \usepackage[T1]{fontenc} 

\def\ii{{\rm i}}  \def\ee{{\rm e}}
  
\def\Ree{\mathrm{Re}}  \def\Imm{\mathrm{Im}}
\def\Ab{{\bf A}}        \def\Eb{{\bf E}}    \def\Fb{{\bf F}}              \def\jb{{\bf j}}            \def\pb{{\bf p}}    \def\qb{{\bf q}}  \def\Rb{{\bf R}}  \def\rb{{\bf r}}      \def\vb{{\bf v}}
  
\def\xx{\hat{\bf x}}    \def\zz{\hat{\bf z}}            

\def\Hh{\hat{\mathcal{H}}}    
     
\def\Ah{\hat{A}}   
        
\def\GEELS{\Gamma_{\rm EELS}}  \def\Gint{\Gamma_{\rm int}}  \def\db{{\bf d}}  

\begin{document}
\def\bibsection{\section*{\refname}}

\title{Plasmon-Mode Parity Revealed by Inelastic Electron Interference}

\author{Akira Yasuhara}
\affiliation{JEOL Ltd., 3-1-2 Musashino, Akishima, Tokyo 196-8558, Japan}

\author{Yamato Kirii}
\affiliation{Department of Materials Science and Engineering, School of Materials and Chemical Technologies, Institute of Science Tokyo, 4259 Nagatsuta, Midori-ku, Yokohama 226-8501, Japan}

\author{F.~Javier~Garc\'{\i}a~de~Abajo}
\email{javier.garciadeabajo@nanophotonics.es}
\affiliation{ICFO--Institut de Ciencies Fotoniques, The Barcelona Institute of Science and Technology, 08860 Castelldefels (Barcelona), Spain}
\affiliation{ICREA--Instituci\'o Catalana de Recerca i Estudis Avan\c{c}ats, Passeig Llu\'{\i}s Companys 23, 08010 Barcelona, Spain}

\author{Takumi Sannomiya}
\email{sannomiya@mct.isct.ac.jp}
\affiliation{Department of Materials Science and Engineering, School of Materials and Chemical Technologies, Institute of Science Tokyo, 4259 Nagatsuta, Midori-ku, Yokohama 226-8501, Japan}
\affiliation{Future Intelligence Visionary Initiative, Institute of Science Tokyo, 4259 Nagatsuta, Midori-ku, Yokohama 226-8501, Japan}

\begin{abstract}
Interactions between free electrons and optical excitations can entangle their quantum states, encoding information on the excitations in the scattered electrons. Here, we use two coherent electron paths passing opposite ends of a silver nanoparticle to reveal its plasmon-mode parity. We find that energy-filtered interference fringes exhibit an approximately $\pi$ phase reversal between resonances dominated by modes of opposite parity. This behavior is interpreted through a two-point electromagnetic response theory that relates the fringe phase and visibility to the specimen response, opening a route to probing spatial correlations in optical excitations and controlling electron--plasmon interactions.

\end{abstract}
\date{\today}
\maketitle

\section{Introduction}

The coherent interaction between fast free electrons and optical excitations has emerged as a promising frontier in free-electron quantum optics, where a single electron acts as a spatially delocalized quantum wave packet that can exchange energy, momentum, and phase with localized photonic or plasmonic modes~\cite{GD2021}. In this regime, the electron wave function can be coherently modulated by optical near fields~\cite{FES2015}, coupled efficiently to optical cavity modes~\cite{KLS2020,WDS2020}, and correlated with emitted light~\cite{DGH2021,FHA2022,proc058}. More recently, electron--photon entanglement has been demonstrated experimentally~\cite{HJS2026,PBB2026}. Because the quantum transition amplitude for exciting a localized mode depends on the spatial overlap between the electron wave functions and the field associated with the mode, shaping the transverse electron wave function and selecting the transmitted electron state provide a means to probe optical excitations according to their spatial symmetry~\cite{AG2014,LGK2021,RGM2021}.

Theoretical proposals have indicated that shaped electron beams can selectively excite plasmon modes according to their spatial symmetry~\cite{UD2016,KIG2022}. Experimentally, plasmon modes have been selectively probed according to their spatial symmetry using phase-shaped electron beams~\cite{GBL2017}. Following developments in free-electron Mach--Zehnder interferometry~\cite{JTM2021}, inelastic electron interferometry was demonstrated with a gold nanoparticle, including a $\pi$ phase shift relative to the elastic signal~\cite{JTG2022}. However, the possibility of distinguishing plasmon resonances of opposite parity through their respective inelastic electron interference phases has remained unexplored. Electron holography has demonstrated that electrons retain partial spatial coherence after exciting bulk and surface plasmons, as revealed by interference fringes, although individual plasmon modes were not resolved~\cite{LF2000,PLV2006,PVS2007,RL2011}. The origin and extent of this coherence have also been investigated theoretically~\cite{SW2005,SL2005,VVL2005,M2026}. 

\begin{figure}[tbp]
\centering \includegraphics[width=1.0\linewidth]{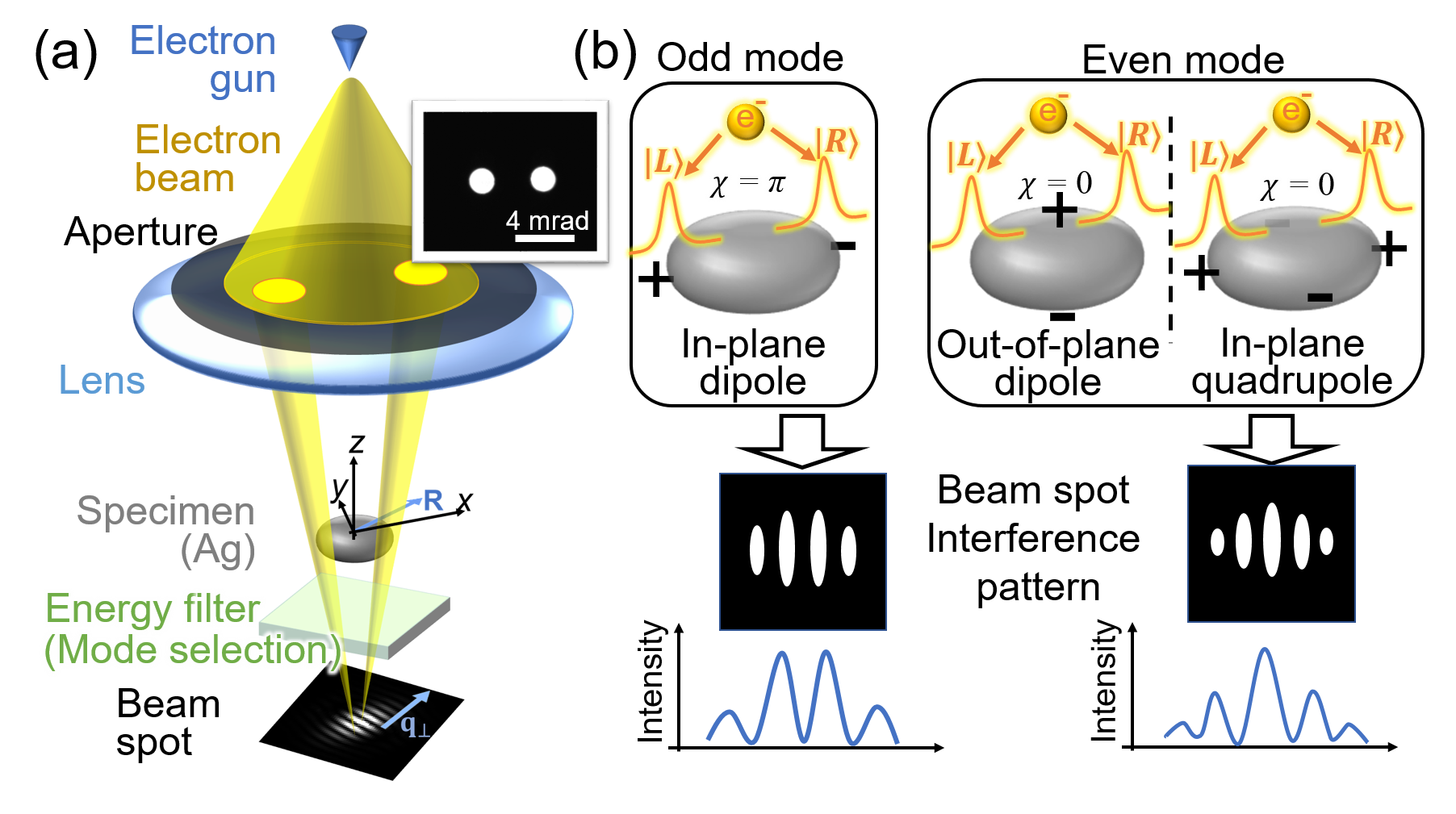}
\caption{Principle of parity-sensitive inelastic electron interference. (a)~Two-beam electron illumination, prepared with a two-hole aperture, excites opposite edges of a single plasmonic particle. An energy filter below the specimen selects a spectral region dominated by a plasmon mode, and the focused beam spot on the detector shows an interference pattern whose fringe position depends on the excited mode. (b)~Odd and even plasmon modes excited simultaneously at opposite edges by the two beams. The fringe position in the focused spot reflects the phase of the excited mode: the odd mode gives an intensity minimum at the center and the even mode a maximum.}
\label{fig:1}
\end{figure}

Here, we demonstrate that inelastic electron interference can distinguish spectrally separated plasmon resonances of opposite parity in the same nanoparticle. Using a two-hole condenser aperture, we split a single electron wave packet into two spatially separated paths that pass opposite edges of a silver nanoparticle [Fig.~\ref{fig:1}(a)]. The paths are subsequently recombined to produce interference fringes. Energy-filtered imaging of the focused probe reveals that the inelastic fringes shift according to the spatial parity of the excited mode [Fig.~\ref{fig:1}(b)], revealing opposite interference phases at energies dominated by plasmon modes of different parity.

\section{Theory of inelastic two-path interference}

To interpret the interference fringe pattern of this two-path electron,  we first develop a theoretical description of energy- and angle-resolved inelastic electron scattering. Denoting by $\ket{L_0}$ and $\ket{R_0}$ the incident electron states along the left ($L$) and right ($R$) paths, respectively, and by $\varphi$ their relative phase, we write the initial state of the electron--specimen system as $(\ket{L_0}+\ee^{\ii\varphi}\ket{R_0})\otimes\ket{0}/\sqrt{2}$, where $\ket{0}$ denotes the ground state of the specimen. After the interaction, the latter can be excited to different states $\ket{n}$ with energies $\hbar\omega_{n0}$ relative to the ground state, while the electron states associated with the two paths become $\ket{L_n}$ and $\ket{R_n}$, respectively, so the inelastic part of the final state is proportional to $\sum_n(\ket{L_n}+\ee^{\ii\varphi}\ket{R_n})\otimes\ket{n}$. The probability that the electron reaches an angle-resolved spectrometer with transverse wave vector $\qb_\perp$ and energy loss $\hbar\omega$ is obtained by coherently adding the two electron-path amplitudes associated with each specimen excitation and then summing the probabilities over the different final specimen states, that is, $d\Gamma(\omega)/d\qb_\perp\propto\sum_{n\ne0}\big|\braket{\qb_\perp|L_n}+\ee^{\ii\varphi}\braket{\qb_\perp|R_n}\big|^2\,\delta(\omega-\omega_{n0})$.

The electron interacts with the specimen electromagnetically, and therefore, for narrow electron beams compared with the characteristic range of spatial variation of the fields associated with an excited state $n$, the interaction does not substantially affect the $\qb_\perp$ distribution of the incident electron, apart from a path-dependent phase $\chi_L^n$ and $\chi_R^n$ (i.e., $\ket{L_n}\approx c_L^n\,\ee^{\ii\chi_L^n}\ket{L_0}$ and $\ket{R_n}\approx c_R^n\,\ee^{\ii\chi_R^n}\ket{R_0}$, with real coupling amplitudes $c_L^n$ and $c_R^n$). For paths centered at transverse positions $\Rb_L$ and $\Rb_R$, we define $\db=\Rb_R-\Rb_L$, so that $\braket{\qb_\perp|L_0}=\ee^{\ii\qb_\perp\cdot\db}\braket{\qb_\perp|R_0}$. Denoting the mode-dependent phase difference as $\chi_n=\chi_R^n-\chi_L^n$, we obtain the energy- and angle-resolved electron probability
\begin{align}\label{paths}
\frac{d\Gamma(\omega)}{d\qb_\perp}&\propto\big|\braket{\qb_\perp|R_0}\big|^2\sum_n\delta(\omega-\omega_{n0})
\\\nonumber
&\times\Big\{(c_L^n)^2+(c_R^n)^2+2c_L^nc_R^n\cos\big[\varphi+\chi_n-\qb_\perp\cdot\db\big]\Big\}.
\end{align}
In the symmetric configuration formed by the two paths and the specimen in our experiment, excitation of odd and even modes imprints the phase differences $\chi_n=\pi$ and $0$, respectively, leading to a relative shift of the corresponding electron interference fringes according to Eq.~(\ref{paths}) [Fig.~\ref{fig:1}].

To obtain a computationally practical theory, we relate the sum over final specimen excitations to the electromagnetic Green tensor $G(\rb,\rb',\omega)$, defined such that $\Eb(\rb,\omega)=-4\pi\ii\omega\int d^3\rb'\,G(\rb,\rb',\omega)\cdot\jb(\rb',\omega)$ is the electric field produced at a position $\rb=(x,y,z)$ by a current density $\jb(\rb,\omega)$ in the frequency domain. We consider the electron to be traveling along the $z$ direction with velocity $v$ and incident transverse wave function $\psi_{i\perp}(\Rb)$, where $\Rb=(x,y)$. Within first-order perturbation theory and the nonrecoil approximation, inelastic electron diffraction can be quantitatively described in terms of the two-point generalized loss-probability function~\cite{GD2021,G2010,NCB2024}  (see Appendices~\ref{app:angle} and \ref{app:micro})
\begin{align}\label{Gtwo}
&\Gamma(\Rb,\Rb',\omega)
\\\nonumber
&=\frac{4e^2}{\hbar}\int dz\,dz'\;\ee^{-\ii\omega(z-z')/v}\;\Imm\{-G_{zz}(\rb,\rb',\omega)\},
\end{align}
where $G_{zz}$ is the longitudinal component of $G$. The diagonal elements $\Gamma(\Rb,\Rb,\omega)=\GEELS(\Rb,\omega)$ coincide with the conventional electron energy-loss spectroscopy (EELS) probability of a point electron. For an electron transmitted with transverse wave vector $\qb_\perp$, we find~\cite{GD2021,G2010,NCB2024}
\begin{align}\label{dGdqG}
\frac{d\Gamma(\omega)}{d\qb_\perp}=\frac{1}{4\pi^2}&\int d^2\Rb\,d^2\Rb'\;\psi_{i\perp}^*(\Rb)\,\psi_{i\perp}(\Rb')
\\\nonumber
&\times\ee^{\ii\qb_\perp\cdot(\Rb-\Rb')}\;\Gamma(\Rb,\Rb',\omega)
\end{align}
for the angle-resolved loss probability.

We now specialize this result to an electron split into two mutually coherent circular electron beams of radius $a$, centered at the transverse positions $\Rb_L$ and $\Rb_R$, with uniform amplitudes and relative phase $\varphi$. Assuming that the generalized loss-probability kernel does not change substantially over the extent of each circle, Eq.~(\ref{dGdqG}) reduces to (see Appendix~\ref{app:two})
\begin{align}\label{finalbis}
\frac{d\Gamma(\omega)}{d\qb_\perp}\approx F(q_\perp)\,\big[\Gamma_L+\Gamma_R+2\,\Gint\cos(\varphi+\chi-\qb_\perp\cdot\db)\big],
\end{align}
where $\Gamma_j=\Gamma(\Rb_j,\Rb_j,\omega)$ and we have separated the modulus and phase of the interpath term as $\Gamma(\Rb_L,\Rb_R,\omega)=\Gint\,\ee^{\ii\chi}$. The diffraction envelope associated with each beam is $F(q_\perp)=J_1^2(q_\perp a)/2\pi q_\perp^2$, where $J_1$ is a Bessel function of the first kind. The interference fringes have a period $2\pi/d$ in the transverse wave vector along the $\db$ direction, and a phase determined by $\varphi+\chi$. Their visibility is
\begin{align}\label{visibility}
V=\frac{2\,\Gint}{\Gamma_L+\Gamma_R}\le1.
\end{align}
The inequality follows from $\Gint^2\le\Gamma_L\Gamma_R$ (see Appendix~\ref{app:two}). Thus, the interference probes the nonlocal response connecting the two electron paths, while its visibility is reduced when the specimen states excited through the two paths have incomplete overlap. For a particle with a mirror plane exchanging the paths, even (odd) modes contribute with a positive (negative) sign to $\Gamma(\Rb_L,\Rb_R,\omega)$, leading to fringes in phase (shifted by $\pi$) relative to the zero-loss reference [Fig.~\ref{fig:1}(b)]. The finite-beam approximation and the mode-symmetry argument are further discussed in Appendices~\ref{app:two} and \ref{app:symmetry}.

\section{Plasmon resonances of opposite parity}

\begin{figure}[tbp]
\centering \includegraphics[width=1.0\linewidth]{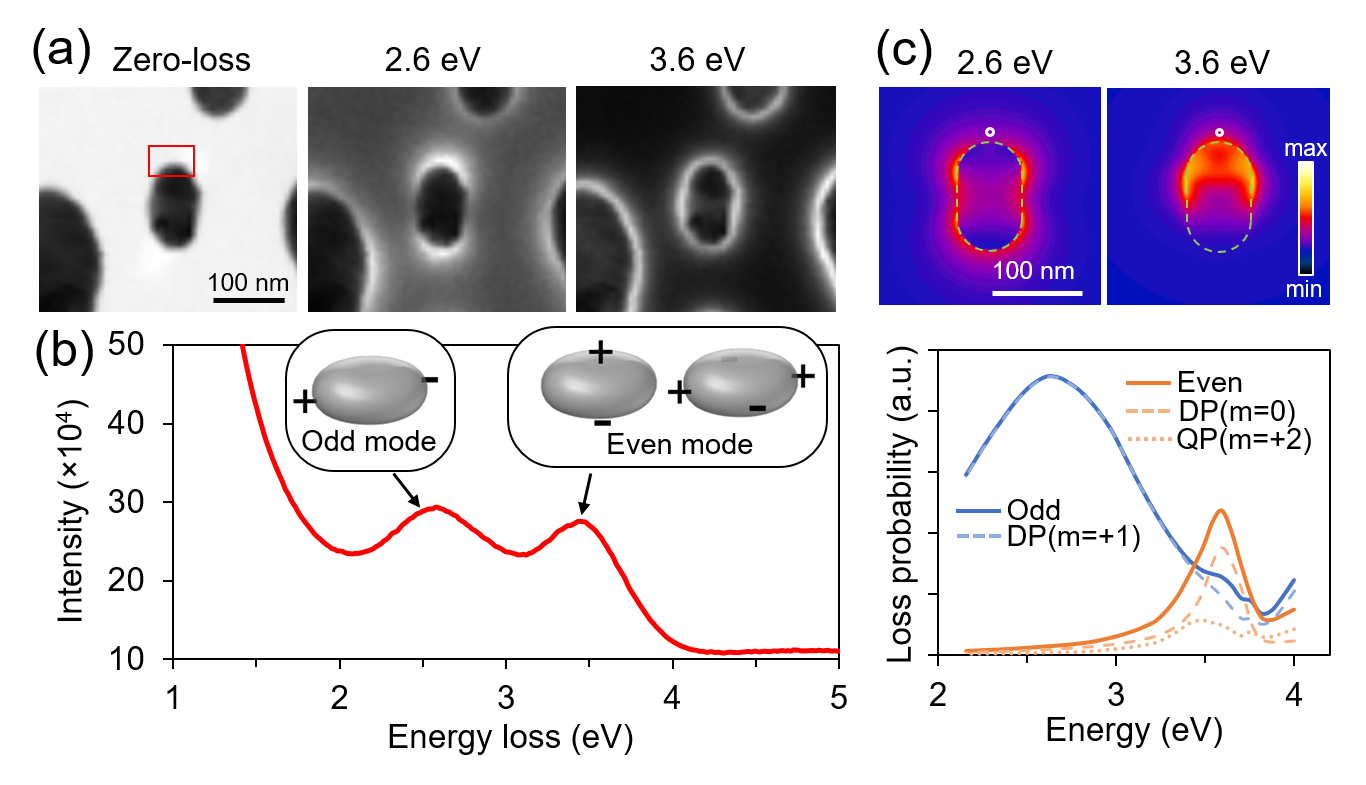}
\caption{Plasmon resonances of opposite parity. (a)~Conventional single-beam EELS maps of a silver particle (center) at zero loss (bright-field image showing the structure), at the odd-mode energy (2.6~eV), and at the even-mode energy (3.6~eV). (b)~Electron energy-loss spectrum of the boxed area in (a). The peaks near 2.6 and 3.6~eV are dominated by odd (in-plane dipole) and even (out-of-plane dipole and in-plane quadrupole) modes, respectively. (c)~MMP simulation of the particle excited by an electron beam passing 10~nm away from the end of the long axis: field maps across the particle center at 2.6 and 3.6~eV (top) and mode-decomposed loss spectra (bottom).}
\label{fig:2}
\end{figure}

To demonstrate parity-dependent two-beam interference, we prepared silver nanoparticles by dewetting a silver film deposited on a 20-nm SiO$_2$ membrane~\cite{YHS2022} and examined them in a JEM-ARM200F microscope operated at 200~kV and equipped with a multihole condenser aperture~\cite{YSH2026,YAS2026}, a CEFID energy filter (CEOS GmbH), and an ELA direct-electron-counting camera (DECTRIS AG)~(see Appendix~\ref{app:experimental} and Fig.~\ref{fig:S1}). We first identified the plasmon modes of a target nanoparticle by conventional single-beam scanning transmission electron microscopy (STEM)-EELS [Fig.~\ref{fig:2}]. We chose an elongated particle [Fig.~\ref{fig:2}(a)], which is expected to support energetically separated odd and even modes. The electron energy-loss spectrum acquired at the end of the long axis [boxed area in Fig.~\ref{fig:2}(a)] exhibits two distinct peaks at 2.6 and 3.6~eV [Fig.~\ref{fig:2}(b)]. The energy-filtered map at 2.6~eV shows the spatial dependence of the EELS signal characteristic of an in-plane dipole, whereas this feature is absent in the map at 3.6~eV [Fig.~\ref{fig:2}(a)].

To assign these peaks, we performed multiple-multipole (MMP) simulations~\cite{H2007_2,KNH2018,ONM2024} of a corresponding particle excited by an electron beam passing 10~nm outside the end of the long axis  (see Appendix~\ref{app:model} and Fig.~\ref{fig:S5}). The loss probability was calculated from the induced field along the electron trajectory~\cite{G2010}, with the integration extending over $\pm1~\mu$m and was decomposed into contributions with different azimuthal multipole indices $m$ [Fig.~\ref{fig:2}(c)]. The 2.6~eV peak originates almost entirely from the in-plane dipole oriented along the long axis (DP, $m=+1$; in-plane dipole). The 3.6~eV peak is dominated by the out-of-plane dipole (DP, $m=0$; out-of-plane dipole) and the in-plane quadrupole (QP, $m=+2$). (The modes with negative $m$ have parity opposite to their positive-$m$ counterparts under reflection through the plane bisecting the two electron paths.)
For the mirror plane bisecting the two electron paths, the dominant in-plane dipole at 2.6~eV has odd parity, whereas the out-of-plane dipole and the quadrupolar contribution identified at 3.6~eV have even parity, as shown schematically in the insets of Fig.~\ref{fig:2}(b). The simulated near-field maps support this assignment: at 2.6~eV the field extends over both ends of the particle, as expected for a dipolar mode, whereas at 3.6~eV it is concentrated near the excited end, reflecting the contribution of higher-order modes. The energy filter thus allows us to select spectral regions dominated by modes of opposite parity.

\begin{figure}[tbp]
\centering \includegraphics[width=0.9\linewidth]{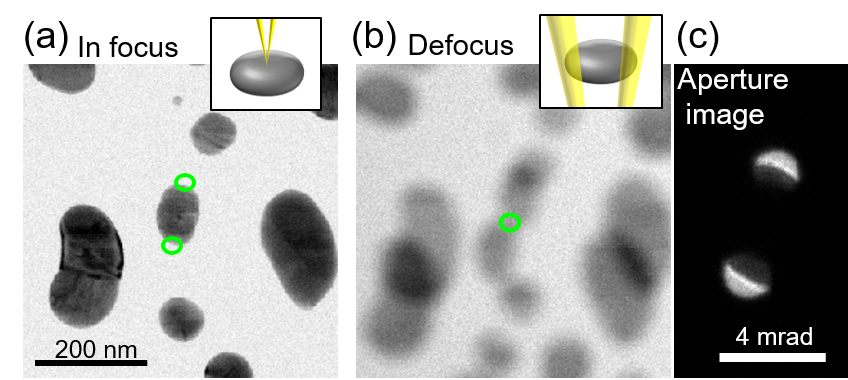}
\caption{Two-beam configuration for plasmon interferometry. (a)~In-focus and (b)~defocused scanned images. (c)~Aperture image at the same defocus as in (b). The green circles indicate the positions of the two electron paths in (a) and the probe position selected for interference-spot imaging in (b).}
\label{fig:3}
\end{figure}

\begin{figure*}[tbp]
\centering \includegraphics[width=0.9\linewidth]{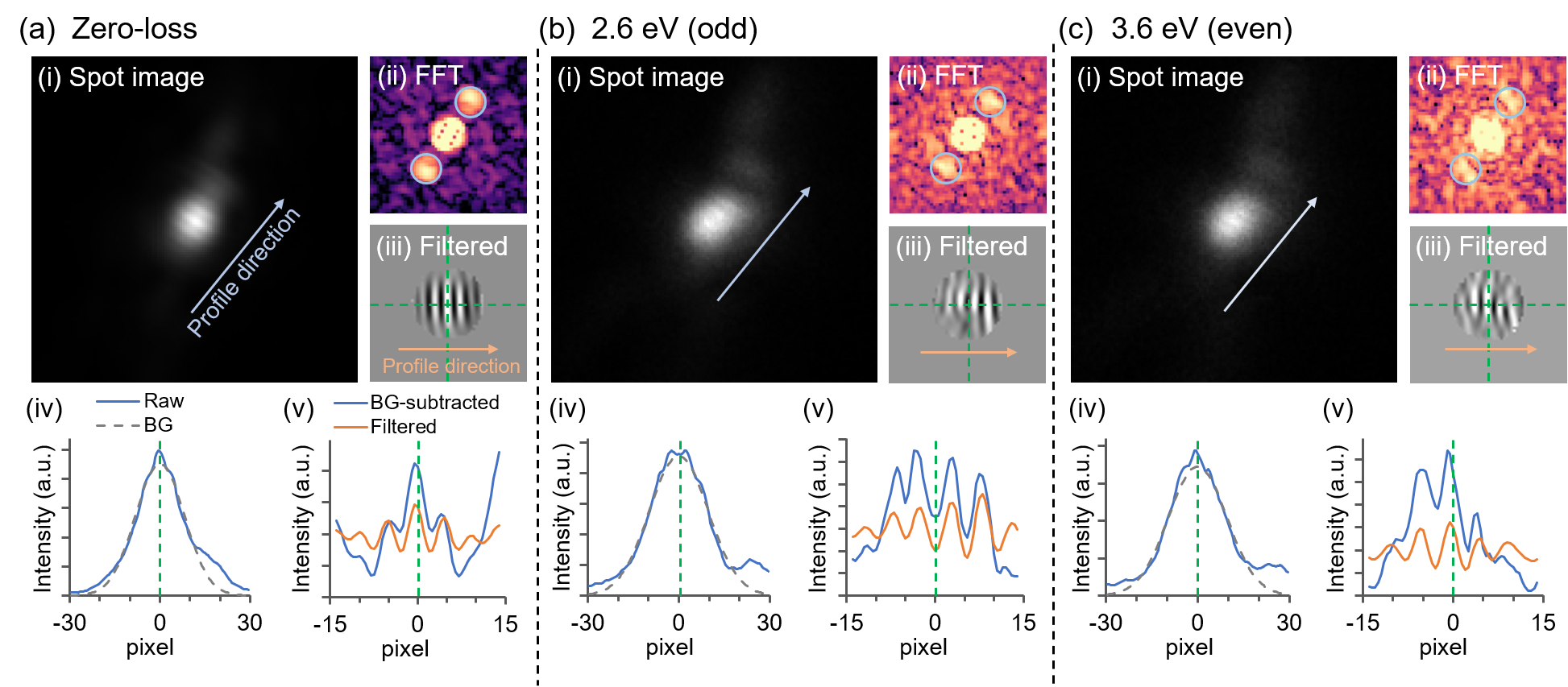}
\caption{Parity-dependent phase reversal of electron interference. Spot images at (a)~zero loss, (b)~2.6~eV (odd mode), and (c)~3.6~eV (even mode). The reference image is recorded at $+0.8$~eV (on the tail of the zero-loss peak) to avoid detector saturation. (i)~Raw data. A Gaussian background (BG) is fitted and subtracted to extract the fringes. (ii)~FFT of the BG-subtracted image. (iii)~Frequency-filtered and rotated spot pattern obtained from the circled areas of the FFT. (iv)~Line profiles of the raw image and fitted BG. (v)~BG-subtracted and frequency-filtered line profiles. The profile center (green dashed line) is determined from the Gaussian fit of the spot image.}
\label{fig:4}
\end{figure*}

\section{Phase reversal in inelastic electron interference}

We set up the two-beam illumination so that the two beams simultaneously pass through the opposite ends of the long axis of this particle [Fig.~\ref{fig:3}]. Because the two beams cross at a common focal point, they coincide in the in-focus condition, and the scanned image is identical to a conventional bright-field image [Fig.~\ref{fig:3}(a)]. When the probe is defocused, the two beams are laterally separated at the specimen plane [inset of Fig.~\ref{fig:3}(b)]. For the experimental defocus of 25~$\mu$m, the beam separation is $d\approx110$~nm, and each beam has an approximate radius $a\approx20$~nm (see Appendix~\ref{app:experimental} and Fig.~\ref{fig:S1}). For the interference measurements, we placed the defocused probe at the position marked by the green circle in Fig.~\ref{fig:3}(b), where the two beams fall on the two ends of the long axis, as indicated by the green circles in Fig.~\ref{fig:3}(a). The aperture image recorded under these conditions [Fig.~\ref{fig:3}(c)] shows the shadow of a particle edge in each of the two beam disks, confirming that each beam grazes one of the two opposite ends.

In this two-edge excitation configuration, the beam spot formed at the focus is imaged on the camera, where the two beams overlap [Fig.~\ref{fig:1}(a)]. Figure~\ref{fig:4} shows the energy-filtered spot images for the zero-loss channel and for the odd (2.6~eV) and even (3.6~eV) inelastic channels. The zero-loss image was formed from the tail of the zero-loss peak at $+0.8$~eV, because the signal at 0~eV is a few orders of magnitude more intense than the rest of the spectrum. For the inelastic channels, we aligned and summed ten images to improve the signal-to-noise ratio while avoiding temporal instability  (see Appendix~\ref{app:spots} and Fig.~\ref{fig:S3}). In all three channels, the raw spot image [subpanels~(i)] consists of a bright, nearly Gaussian envelope on which interference fringes are superimposed. After subtraction of a fitted Gaussian background, the fast Fourier transform (FFT) of the residual [subpanels~(ii)] shows a pair of side peaks (circles) roughly in the same spatial frequency range in all channels, confirming that interference fringes are present in both inelastic channels as well as in the elastic one. Fourier filtering around these side peaks yields the fringe patterns in subpanels~(iii), and the line profiles across the fringes are plotted in subpanels~(iv) and (v), with the origin fixed at the center of the fitted Gaussian envelope (the center positions are indicated by green dashed lines; see Appendix~\ref{app:fringes} and Fig.~\ref{fig:S4}).

The fringe positions relative to the envelope center reveal the parity-dependent phase. In the zero-loss channel, the fringes have a maximum at the center [Fig.~\ref{fig:4}(a)(v)], defining the experimental phase reference. In the 2.6~eV channel, dominated by the odd dipole, the central fringe is instead a minimum flanked by two maxima [Fig.~\ref{fig:4}(b)(v)], revealing a half-period shift. In the 3.6~eV channel, dominated by even modes, a maximum is again found at the center, in phase with the elastic fringes [Fig.~\ref{fig:4}(c)(v)]. A quantitative fit to the interference fringes yields phase shifts of $(0.86\pm0.08)\,\pi$ and $(0.07\pm0.08)\,\pi$ for the 2.6- and 3.6-eV channels, respectively, relative to the zero-loss reference (see Fig.~\ref{fig:S7} in Appendix~\ref{app:phases}). These values are consistent with the theoretically predicted phase differences $\chi=\pi$ and 0 for odd- and even-mode excitations, respectively.

The presence of interference fringes in the inelastic channels demonstrates that coherence between the two electron paths is partially preserved after plasmon excitation, requiring a nonzero overlap between the specimen states excited through the two paths [Eq.~(\ref{paths})]. The half-period shift cannot be explained by an imbalance between the intensities of the two electron paths alone. Such an imbalance or an incoherent background reduces the fringe visibility without shifting its phase [Eq.~(\ref{visibility})]. The low visibility may also reflect limited source coherence, instrumental instability, and excitations of the SiO$_2$ membrane created independently at the two beam positions. In addition, the tail of the odd-dipole resonance overlaps the even modes at 3.6~eV [Fig.~\ref{fig:2}(b)], reducing the visibility through partial cancellation of opposite-parity contributions to the off-diagonal loss-probability term [Eq.~(\ref{finalbis})]. The small deviations from the ideal phases may arise from departures of the particle geometry from mirror symmetry and residual contributions of the zero-loss peak, particularly at 2.6~eV.

\section{Conclusion}

In summary, we have demonstrated quantum interference of a free electron that coherently excites plasmon modes through two spatially separated paths. The electron acquires a phase shift determined by the spatial parity of the excited mode, which we read out directly as a shift of inelastic interference fringes in the detector plane. The two-beam loss-probability formalism accounts for the observed fringe patterns and the parity-dependent phase shift. These results demonstrate that localized optical modes can be coherently excited through spatially separated electron paths, opening opportunities for accessing nonlocal electromagnetic correlations in nanostructures and controlling electron--plasmon entanglement.

\section*{Acknowledgments}

This work was supported in part by the Kazato Research Foundation (2013), JST CREST (JPMJCR25I3), JST FOREST (JPMJFR213J), the European Research Council (Adv. Grant 101141220-QUEFES) and the Spanish MICIU (PID2024-157421NB-I00 and Severo Ochoa CEX2024-001490-S).

\clearpage
\onecolumngrid
\appendix
\setcounter{secnumdepth}{2}
\numberwithin{equation}{section}
\numberwithin{figure}{section}
\numberwithin{table}{section}
\renewcommand{\theequation}{\thesection\arabic{equation}}
\renewcommand{\thefigure}{\thesection\arabic{figure}}
\renewcommand{\thetable}{\thesection\arabic{table}}

\section{Electron-optical configuration}\label{app:experimental}

\begin{figure}[H]
\centering \includegraphics[width=0.7\linewidth]{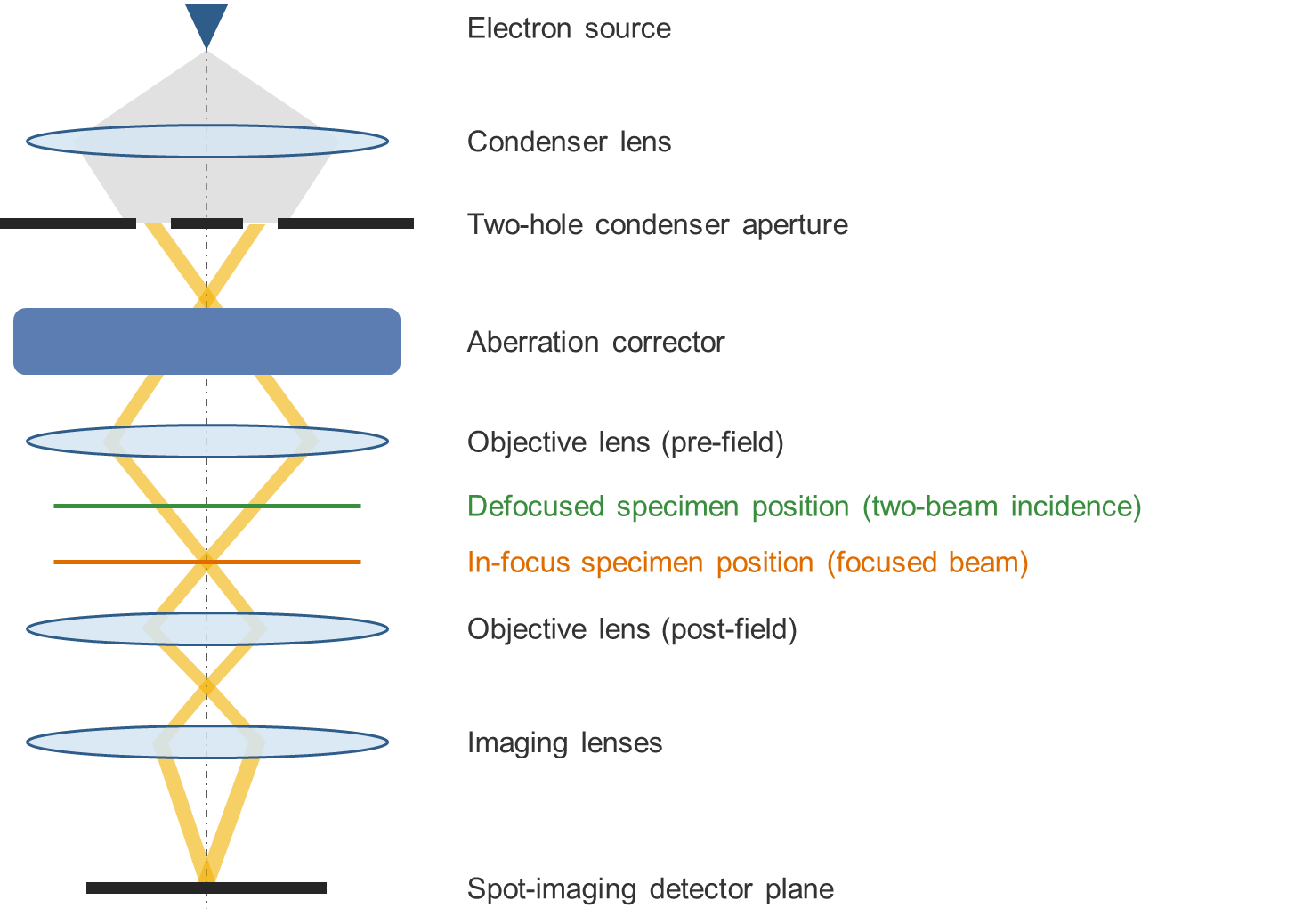}
\caption{Electron-optical setup for two-beam interference. The two-hole condenser aperture selects two beams, which are focused to a common crossover by the objective pre-field. At the defocused specimen position (green), the two beams pass the particle at separated positions. At the in-focus position (orange), they coincide. The post-field and imaging lenses project the crossover onto the spot-imaging detector plane, where the two beams interfere. The post-column energy filter further projects this plane onto the detector. The energy selection is performed by shifting the incident electron energy.}
\label{fig:S1}
\end{figure}

Figure~\ref{fig:S1} shows the electron-optical configuration used for the two-beam experiments. The measurements were performed on a JEM-ARM200F instrument equipped with an aberration corrector, a CEFID energy filter (CEOS GmbH), and a DECTRIS ELA hybrid-pixel electron-counting detector, operated at 200 kV. A two-hole condenser aperture selects two beams from the illumination, which is prepared by selecting two openings from a six-hole aperture fabricated by focused-ion-beam milling~\cite{YSH2026,YAS2026} using an additional larger condenser aperture. Each beam has a convergence half-angle of 0.8 mrad, and the two beams are separated by an angle of $\sim4.4$ mrad (Fig.~\ref{fig:S2}a). The objective pre-field focuses both beams to a common crossover. When the specimen is placed at this in-focus position, the two beams coincide and form a focused probe of approximately 1.6 nm (FWHM) for a single disk. For the two-beam experiments, the specimen is placed at a defocused position (25~$\mu$m defocus), where the two beams are laterally separated. At this defocus, each beam forms a spot of approximately 40 nm. The corresponding beam separation at the specimen is approximately 110 nm, so that the two beams pass the opposite ends of the long axis of the silver particle. The post-specimen lenses image the crossover plane onto the detector through the energy filter, so the detector records the spot in which the two beams overlap and interfere (spot imaging). The energy-filtered spot images were formed using a 0.5~eV energy slit. 

\section{Aperture-based interference patterns}\label{app:aperture}

\begin{figure}[H]
\centering \includegraphics[width=\linewidth]{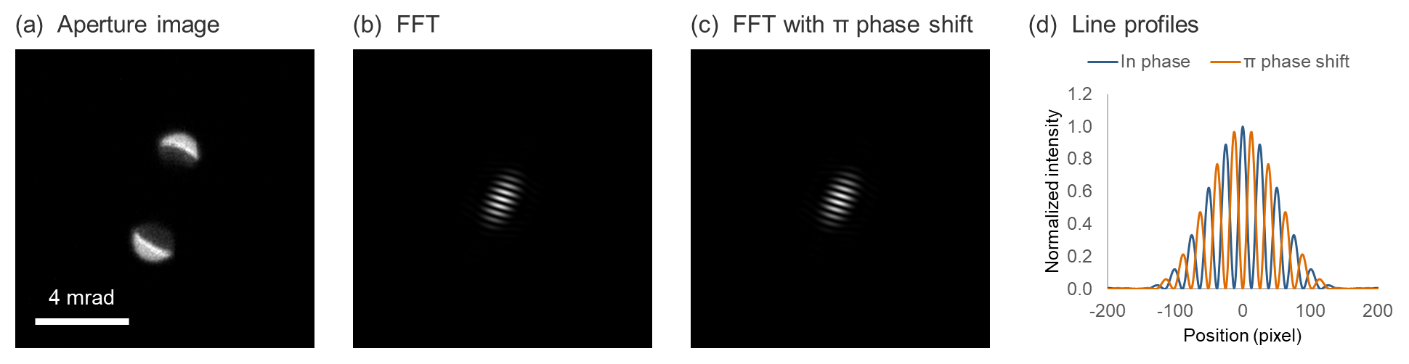}
\caption{Interference patterns for opposite relative phases. (a)~Experimental image of the two-hole condenser aperture, showing the partial shadowing of both electron beams by the particle. (b)~Intensity of the Fourier transform of the aperture image, corresponding to the spot pattern expected for in-phase (even) excitation. (c)~Same as (b), with a $\pi$ phase shift applied to one of the two disks, mimicking an odd excitation. (d)~Line profiles across the fringes of (b) and (c).}
\label{fig:S2}
\end{figure}

An illustrative interference pattern can be obtained from the squared modulus of the Fourier transform of the two-hole aperture function. Figure~\ref{fig:S2}a shows the experimental aperture image including the particle edge, and Fig.~\ref{fig:S2}b shows the intensity pattern of its Fourier transform. The pattern consists of fringes modulated on an envelope spot corresponding to the shape of the aperture disk. The diffraction envelope obtained from the aperture image may differ from that of the inelastically scattered electrons because the excitation probability depends on the electron position relative to the particle, as illustrated by the electron energy-loss spectroscopy (EELS) maps in Fig.~\ref{fig:2}(a). Figure~\ref{fig:S2}c shows the same calculation with a phase of $\pi$ added to one of the two disks, mimicking the interference expected for an odd-parity excitation. The line profiles across the fringes (Fig.~\ref{fig:S2}d) show that the in-phase pattern has an intensity maximum at the spot center, whereas the $\pi$-shifted pattern has a minimum at the center flanked by two symmetric maxima. In other words, the fringes are shifted by half a period, while the envelope is unchanged.

\begin{figure}[H]
\centering \includegraphics[width=0.82\linewidth]{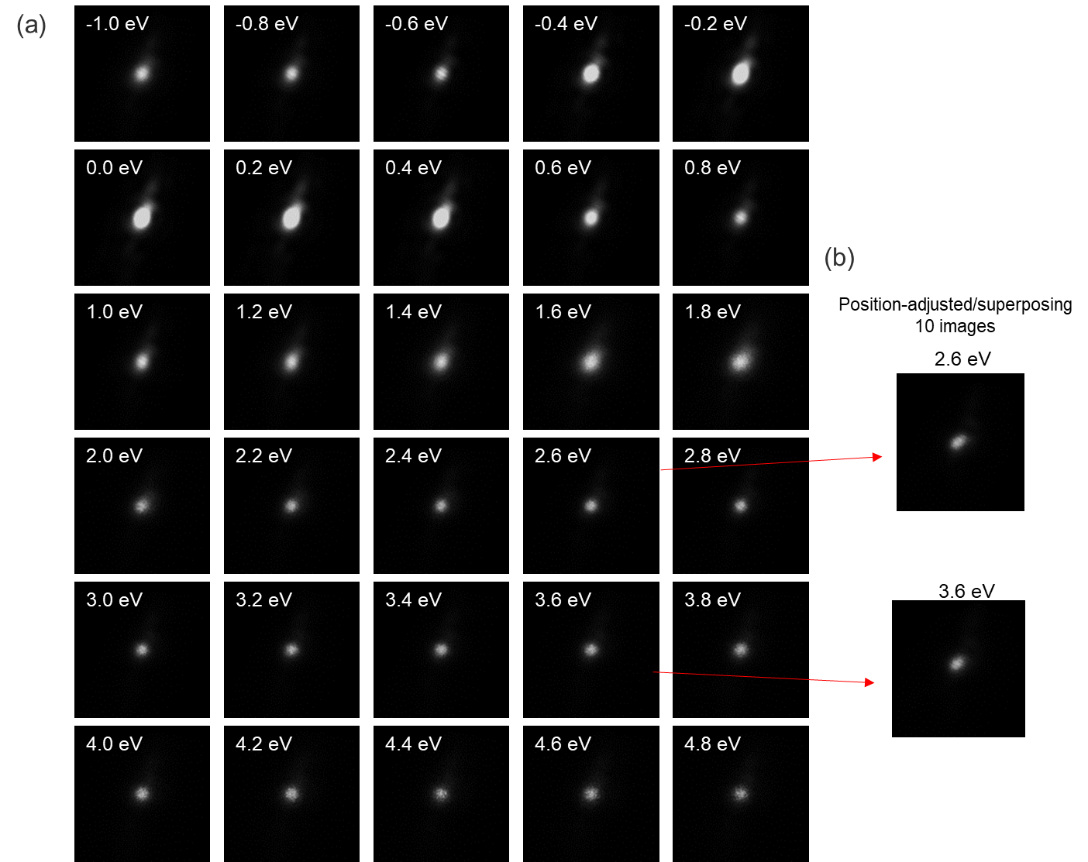}
\caption{Energy-filtered spot images. (a)~Images recorded from $-1.0$ eV to 4.8 eV (0.2 eV step, 0.5 eV slit width). (b)~Spot images at 2.6 eV and 3.6 eV obtained by position-adjusting and superposing ten images. Each image is contrast-adjusted by its maximum intensity.}
\label{fig:S3}
\end{figure}

\section{Energy-filtered spot images}\label{app:spots}

\begin{figure}[H]
\centering \includegraphics[width=0.9\linewidth]{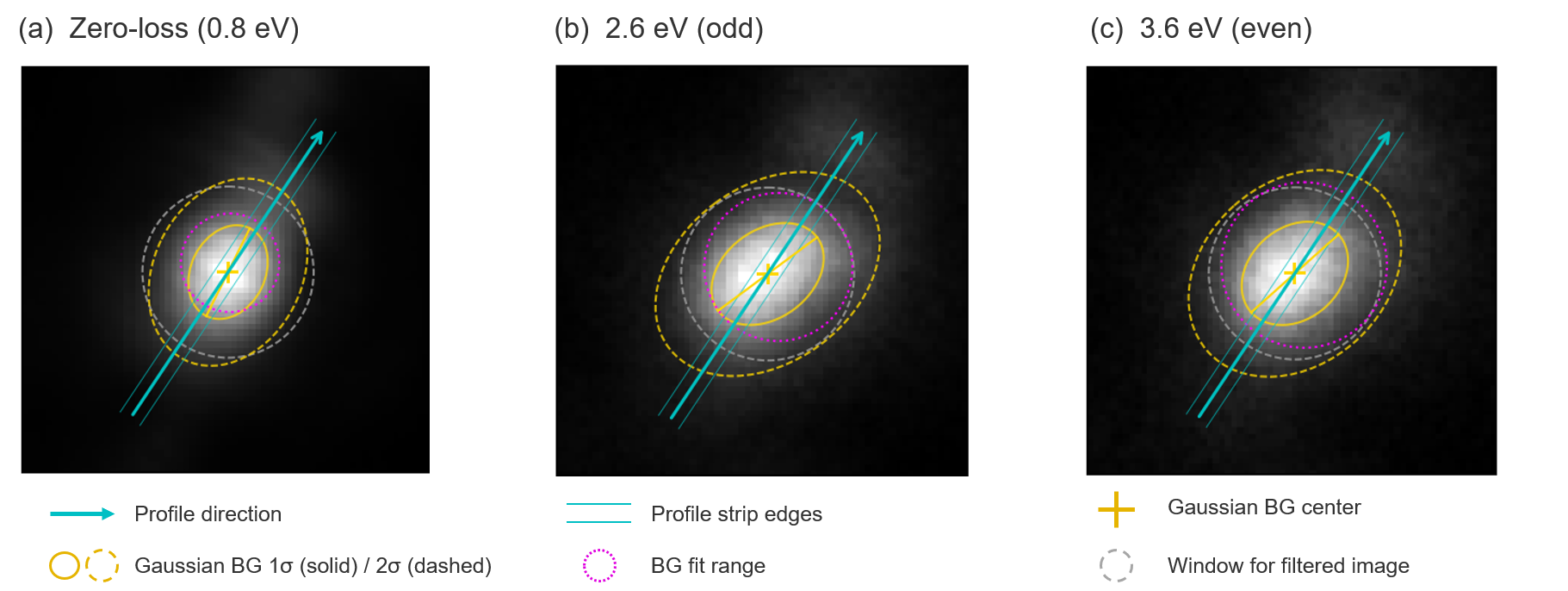}
\caption{Procedure for extracting interference fringes. Raw spot images at (a)~zero loss (recorded at $+0.8$~eV), (b)~2.6~eV (odd mode), and (c)~3.6~eV (even mode). The overlays indicate the direction and width of the line profiles, their origin, the contours and fitting range of the Gaussian background, and the area selected for Fourier filtering. }
\label{fig:S4}
\end{figure}

Figure~\ref{fig:S3}a shows energy-filtered spot images recorded from $-1.0$ eV to 4.8 eV in steps of 0.2 eV, with an energy-selecting slit width of 0.5 eV. Near zero loss ($-0.4$ to 0.4 eV), the spot intensity saturates the detector. The zero-loss reference in Fig.~\ref{fig:4}(a) was therefore recorded at $+0.8$ eV. Since the plasmon-loss channels are much weaker, to improve the signal-to-noise ratio at the odd- (2.6 eV) and even-mode (3.6 eV) energies, ten images were position-adjusted (by fitting each image with a Gaussian function and aligning the images at the centers) and superposed (Fig.~\ref{fig:S3}b). These summed images were used for the fringe analysis in Fig.~\ref{fig:4} and in Fig.~\ref{fig:S4}.

\section{Fringe extraction procedure}\label{app:fringes}

For the background subtraction of the spot images, the spot center was first estimated by smoothing the image with kernel median filtering and averaging the images, followed by a centroid analysis of the 50\% thresholding of the intensity of the smoothed image. A two-dimensional Gaussian background was then fitted to the raw image within a fitting range indicated by violet dashed circles in Fig.~\ref{fig:S4}. The fitted Gaussian center is indicated by the yellow cross, and its width is shown by the yellow ellipse. This Gaussian fitting was separately performed for each of the three energy channels. A sideband filter was applied in the Fourier domain around the fringe frequency, which was the same for all three channels. The filtered image window shown in Fig.~\ref{fig:4} is shown by gray circles. The line profiles were taken along the blue arrow over a length of 59 pixels and averaged over a strip width of 4 pixels, with the origin at the center of the fitted Gaussian background.

\section{Electromagnetic modeling of plasmon modes}\label{app:model}

\begin{figure}[H]
\centering \includegraphics[width=0.35\linewidth]{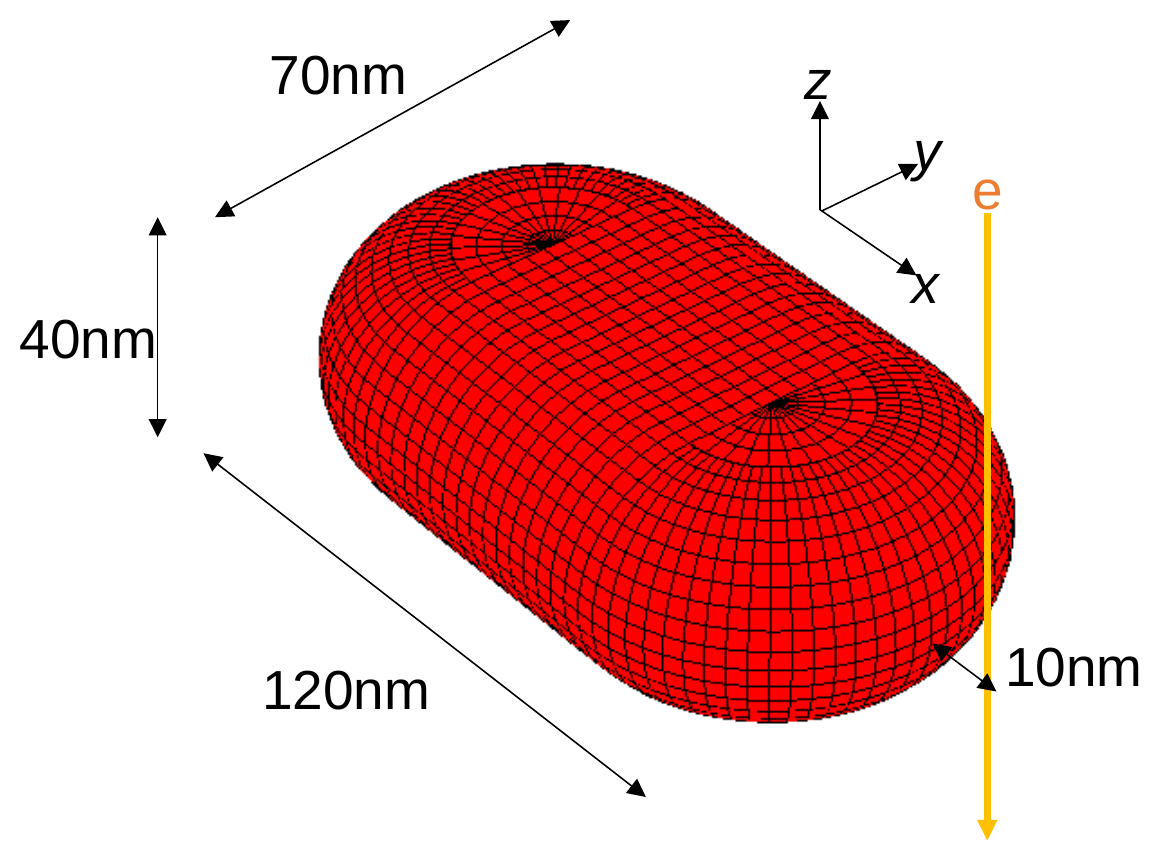}
\caption{Electromagnetic simulation geometry. We plot the Ag particle used in the MMP simulation (120 nm $\times$ 70 nm $\times$ 40 nm). The electron beam (yellow arrow) travels along $z$ and passes 10~nm away from the end of the long axis.}
\label{fig:S5}
\end{figure}

The electromagnetic simulations in Fig.~\ref{fig:2}(c) were performed with the multiple-multipole (MMP) method \cite{H2007_2,KNH2018,ONM2024}. The Ag particle was modeled as a rounded body with a length of 120 nm, a width of 70 nm, and a height of 40 nm (Fig.~\ref{fig:S5}), using the dielectric function of Ag from Johnson and Christy \cite{JC1972}. The electron beam travels along $z$ and passes 10 nm outside the end of the long ($x$) axis. The EELS probability was calculated by integrating the induced field along the electron trajectory over a range of $\pm1~\mu$m~\cite{G2010} and decomposed into contributions from individual multipoles: the in-plane dipole ($m=+1$), the out-of-plane dipole ($m=0$), and the in-plane quadrupole ($m=+2$). The substrate was not included in the simulation.

\section{Beam-position stability during the energy scan}\label{app:stability}

\begin{figure}[H]
\centering \includegraphics[width=\linewidth]{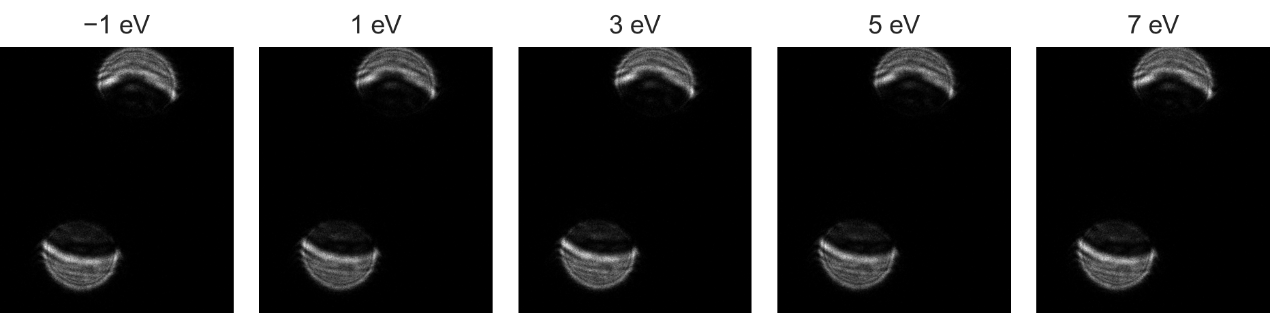}
\caption{Beam-position stability during energy selection. We show specimen-defocused aperture images recorded during the energy scan. The disk positions and the particle shadows remain stable within the estimated 1.5-nm uncertainty.}
\label{fig:S6}
\end{figure}

The energy channels in Fig.~\ref{fig:4} and in Fig.~\ref{fig:S3} were selected by scanning the high tension of the microscope while keeping the energy-selecting slit fixed. A change in the electron energy could, in principle, displace the two beams relative to the particle, for example through the chromatic aberration of the illumination optics. To exclude this, we recorded energy-scanned aperture images, under the illumination conditions of the interference measurements, at energy losses from $-1$ eV to 7 eV in steps of 2 eV (Fig.~\ref{fig:S6}). Each image shows the two beam disks, each containing the shadow of one end of the particle, as in Fig.~\ref{fig:3}(c). All images were cropped at the same pixel positions. The particle shadows within the disks also remain unchanged. Cross-correlation image analysis shows that the image shift is estimated to be $<1.5$ nm, which is much smaller than the beam spot size of approximately 40 nm. The positions of the two beams relative to the particle thus remain stable within the estimated 1.5-nm uncertainty across the energy channels, supporting a direct comparison of the interference fringes in Fig.~\ref{fig:4}.

\section{Quantitative determination of interference phases}\label{app:phases}

\begin{figure}[H]
\centering \includegraphics[width=0.6\linewidth]{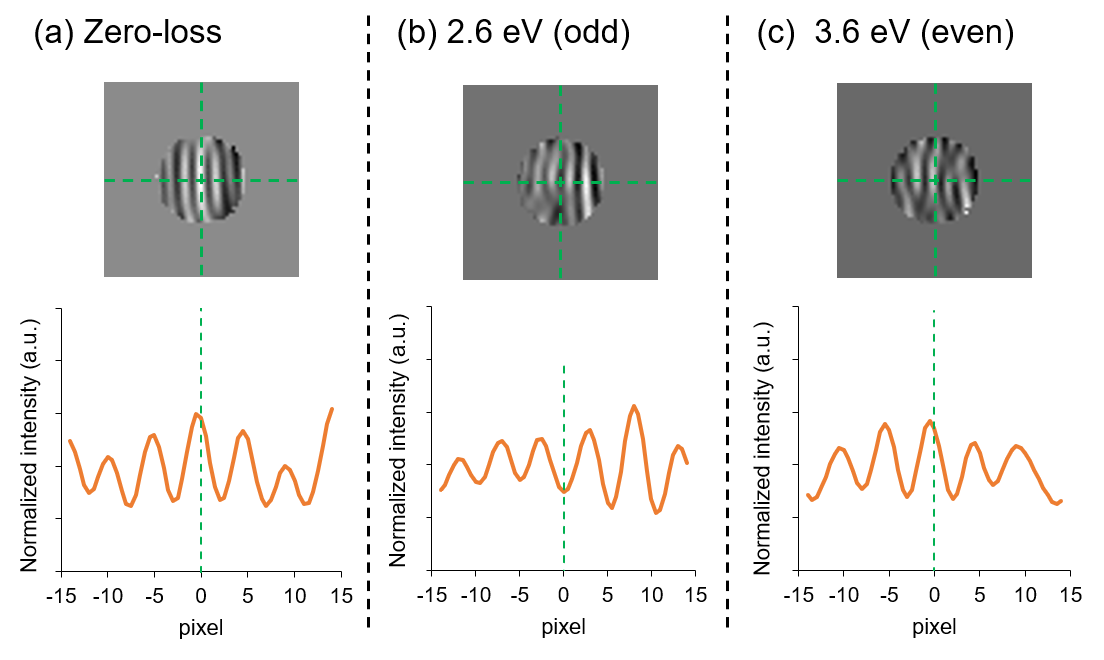}
\caption{Extraction of interference phases. (a)~Zero-loss reference recorded at $+0.8$~eV, (b)~odd-mode resonance at 2.6~eV, and (c)~even-mode resonance at 3.6~eV. The upper panels show the FFT-filtered spot images normalized by their fitted background Gaussian envelopes. The lower panels show the corresponding intensity profiles taken along the horizontal green dashed lines in the upper panels.}
\label{fig:S7}
\end{figure}

To determine the interference phases, we divide the FFT-filtered spot images of Fig.~\ref{fig:4} by their fitted Gaussian envelopes. This suppresses the overall intensity variation and makes the interference fringes more apparent. The resulting images and their line profiles are shown in Fig.~\ref{fig:S7}. We fit the profiles near the Gaussian centers to a cosine function with a common spatial frequency $k_0$, determined from the positions of the Fourier sidebands in Fig.~\ref{fig:4}. The extracted phases relative to the fitted Gaussian centers are $(0.12\pm0.02)\,\pi$, $(0.99\pm0.07)\,\pi$, and $(0.19\pm0.08)\,\pi$ for the zero-loss reference, odd-mode resonance, and even-mode resonance, respectively. Taking the zero-loss channel as the phase reference, we obtain shifts of $(0.86\pm0.08)\,\pi$ and $(0.07\pm0.08)\,\pi$ for the odd- and even-mode resonances, respectively. The uncertainties are estimated from those of the fitted Gaussian centers, which determine the origins of the line profiles.

\section{Theory of angle-resolved inelastic electron scattering}\label{app:angle}\label{sm:angleresolved}

We consider a monochromatic free electron moving with velocity $v$ along the $z$ direction and interacting with a specimen. The electron is prepared in an incident state $\psi_i(\rb)\,\ee^{-\ii\varepsilon_it}$ of well-defined energy $\hbar\varepsilon_i$. Electron beams in electron microscopes feature small divergence angles (i.e., they are made of components with transverse wave vectors $\lesssim10^{-2}q_i$, where $q_i$ is the incident longitudinal wave vector), which allows us to neglect the variation of the incident transverse wave function $\psi_{i\perp}$ with $z$ along the interaction region (i.e., $\psi_{i\perp}$ is taken to be constant during the interaction).
Near the specimen--electron interaction region, the incident electron wave function and a final plane-wave state can then be written as~\cite{G2010}
\begin{align}\label{sm:wf}
\psi_i(\rb)=\frac{\ee^{\ii q_iz}}{\sqrt{L}}\,\psi_{i\perp}(\Rb),\qquad\qquad
\psi_f(\rb)=\frac{\ee^{\ii(q_fz+\qb_\perp\cdot\Rb)}}{\sqrt{LA}},
\end{align}
where we adopt the notation $\rb=(\Rb,z)$ with $\Rb=(x,y)$, $L$ and $A$ are the quantization length and area, respectively, the incident transverse wave function is normalized as $\int d^2\Rb\,|\psi_{i\perp}(\Rb)|^2=1$, and the final wave function is taken as a plane wave with longitudinal and transverse wave vectors $q_f$ and $\qb_\perp$. The plane waves $\psi_f$ thus represent a basis of final electron states onto which the transmitted electron wave function is projected. Additionally, we adopt the nonrecoil approximation, in which the electron energy change is determined by the change in its longitudinal wave vector [i.e., $\hbar(\varepsilon_f-\varepsilon_i)\approx\hbar(q_f-q_i)v$, where $\hbar\varepsilon_f$ is the final electron energy]. The interaction can also modify the transverse wave vector through the phase imprinted on the electron, but its contribution to the energy is of second order in the small scattering angle and is neglected.

Working within first-order perturbation theory and including retardation, we can write the probability that the electron undergoes an energy loss $\hbar\omega$ (per unit of frequency $\omega$) as $\Gamma(\omega)=\int d^2\qb_\perp\,[d\Gamma(\omega)/d\qb_\perp]$ with~\cite{G2010,GD2021}
\begin{align}\label{sm:dGdq}
\frac{d\Gamma(\omega)}{d\qb_\perp}=\frac{e^2}{\pi^2\hbar}\int d^3\rb\,d^3\rb'\;\psi_{i\perp}^*(\Rb)\,\psi_{i\perp}(\Rb')\;\ee^{\ii\qb_\perp\cdot(\Rb-\Rb')}\,\ee^{-\ii\omega(z-z')/v}\;\Imm\{-G_{zz}(\rb,\rb',\omega)\},
\end{align}
where $G_{zz}=\zz\cdot G\cdot\zz$ and $G(\rb,\rb',\omega)$ is the electromagnetic Green tensor, which relates the electric field to the current density $\jb(\rb,\omega)$ that produces it as $\Eb(\rb,\omega)=-4\pi\ii\omega\int d^3\rb'\,G(\rb,\rb',\omega)\cdot\jb(\rb',\omega)$ in the presence of the specimen (in Gaussian units). Equation~(\ref{sm:dGdq}), which coincides with the second-last equation of Sec.~II in Ref.~\cite{G2010} (where $\qb_\perp$ is denoted $\pb_{f\perp}$), is derived from first principles in Appendix~\ref{app:micro}, following the same methods as in Ref.~\cite{GD2021}. The quantity $d\Gamma(\omega)/d\qb_\perp$ gives the probability that the electron undergoes an energy loss $\hbar\omega$ and is scattered to a transmitted state of lateral wave vector $\qb_\perp$. It is normalized in such a way that $\int_0^\infty d\omega\int d^2\qb_\perp\,[d\Gamma(\omega)/d\qb_\perp]$ gives the total inelastic scattering probability. Incidentally, the longitudinal wave vector changes very little (just by $\omega/v\ll q_i$), which permits relating $\qb_\perp$ to the deflection angle of the transmitted electron as $\theta\approx q_\perp/q_i$, so the probability per unit solid angle $\Omega$ becomes $d\Gamma(\omega)/d\Omega=q_i^2\,d\Gamma(\omega)/d\qb_\perp$.

It is convenient to introduce the two-point generalized loss-probability function
\begin{align}\label{sm:Gtwo}
\Gamma(\Rb,\Rb',\omega)=\frac{4e^2}{\hbar}\int dz\,dz'\;\ee^{-\ii\omega(z-z')/v}\;\Imm\{-G_{zz}(\Rb,z,\Rb',z',\omega)\}
\end{align}
[cf.~Eq.~(\ref{Gtwo})], which allows us to recast Eq.~(\ref{sm:dGdq}) into
\begin{align}\label{sm:dGdqG}
\frac{d\Gamma(\omega)}{d\qb_\perp}=\frac{1}{4\pi^2}\int d^2\Rb\,d^2\Rb'\;\psi_{i\perp}^*(\Rb)\,\psi_{i\perp}(\Rb')\;\ee^{\ii\qb_\perp\cdot(\Rb-\Rb')}\;\Gamma(\Rb,\Rb',\omega).
\end{align}
In virtue of the reciprocity relation $G_{zz}(\rb,\rb',\omega)=G_{zz}(\rb',\rb,\omega)$, the generalized loss probability satisfies the property
\begin{align}\label{sm:GammaRRproperty}
\Gamma^*(\Rb,\Rb',\omega)=\Gamma(\Rb',\Rb,\omega),
\end{align}
and consequently, Eq.~(\ref{sm:dGdqG}) yields real numbers. Additionally, the diagonal elements
\begin{align}\label{sm:EELS}
\Gamma(\Rb,\Rb,\omega)=\frac{4e^2}{\hbar}\int dz\,dz'\;\cos\!\left[\frac{\omega(z-z')}{v}\right]\;\Imm\{-G_{zz}(\Rb,z,\Rb,z',\omega)\}\equiv\GEELS(\Rb,\omega)
\end{align}
coincide with the conventional EELS probability for a classical point electron moving with impact parameter $\Rb$ (see Eq.~(13) of Ref.~\cite{G2010}). Now, the integral of Eq.~(\ref{sm:dGdqG}) over all directions of transmission is readily carried out by using the identity $\int d^2\qb_\perp\,\ee^{\ii\qb_\perp\cdot(\Rb-\Rb')}=(2\pi)^2\delta(\Rb-\Rb')$, which leads to
\begin{align}\label{sm:total}
\int d^2\qb_\perp\,\frac{d\Gamma(\omega)}{d\qb_\perp}=\int d^2\Rb\;|\psi_{i\perp}(\Rb)|^2\;\GEELS(\Rb,\omega),
\end{align}
and therefore, the loss probability reduces to the classical result averaged over the transverse profile of the beam intensity if all the inelastically scattered electrons are collected~\cite{RH1988,G2010}.

\section{Theory of two-path interference}\label{app:two}\label{sm:twobeam}

We now specialize the above results to an electron beam that is split into two mutually coherent paths of uniform amplitude over circles of radius $a$ centered at the lateral positions $\Rb_L$ and $\Rb_R$, as defined, for example, by the passage of an electron plane wave through two (left and right) circular holes. The transverse wave function at the position of the sample then becomes
\begin{align}\label{sm:twobeams}
\psi_{i\perp}(\Rb)=\frac{1}{\sqrt{2\pi a^2}}\Big[\Theta(a-|\Rb-\Rb_L|)+\ee^{\ii\varphi}\,\Theta(a-|\Rb-\Rb_R|)\Big],
\end{align}
where $\Theta$ is the step function and $\varphi$ accounts for a possible phase difference between the two electron paths. We consider nonoverlapping circles (i.e., $d\ge2a$, where $d=|\db|$ and $\db=\Rb_R-\Rb_L$), so Eq.~(\ref{sm:twobeams}) is normalized.

Upon insertion of Eq.~(\ref{sm:twobeams}) into Eq.~(\ref{sm:dGdqG}), we find four terms in which $\Rb$ and $\Rb'$ are each restricted to one of the two circles. Now, we approximate the lateral coordinates $\Rb$ and $\Rb'$ inside $G_{zz}$ by their values at the centers of the corresponding circles, under the assumption that the Green tensor does not change substantially over the extent of the circles. This is equivalent to setting $\Gamma(\Rb,\Rb',\omega)\approx\Gamma(\Rb_j,\Rb_{j'},\omega)$ when $\Rb$ and $\Rb'$ lie inside circles $j$ and $j'$, respectively (with $j,j'\in\{L,R\}$). This approximation also neglects the effect of the transverse momentum transfer induced by the specimen on the diffraction pattern of each electron path, assuming that the associated wave vectors are small compared with the intrinsic spread $\sim1/a$. The remaining integrals reduce to the Fourier transform of a circle,
\begin{align}\label{sm:disk}
\int_{|\Rb-\Rb_j|<a}\!\!\!\!\!\!d^2\Rb\;\ee^{\ii\qb_\perp\cdot\Rb}
=2\pi\,\ee^{\ii\qb_\perp\cdot\Rb_j}\int_0^a\!R\,dR\,J_0(q_\perp R)
=\frac{2\pi a}{q_\perp}\,J_1(q_\perp a)\;\ee^{\ii\qb_\perp\cdot\Rb_j},
\end{align}
where we have used the relation $[xJ_1(x)]'=xJ_0(x)$. Putting these elements together, we find
\begin{align}\label{sm:fourterms}
\frac{d\Gamma(\omega)}{d\qb_\perp}\approx F(q_\perp)\,\Big[\Gamma(\Rb_L,\Rb_L,\omega)+\Gamma(\Rb_R,\Rb_R,\omega)
+\Gamma(\Rb_L,\Rb_R,\omega)\,\ee^{\ii(\varphi-\qb_\perp\cdot\db)}
+\Gamma(\Rb_R,\Rb_L,\omega)\,\ee^{-\ii(\varphi-\qb_\perp\cdot\db)}\Big],
\end{align}
where
\begin{align}\label{sm:Airy}
F(q_\perp)=\frac{1}{4\pi^2}\,\frac{1}{2\pi a^2}\left[\frac{2\pi a}{q_\perp}J_1(q_\perp a)\right]^2=\frac{J_1^2(q_\perp a)}{2\pi q_\perp^2}.
\end{align}
Finally, using Eqs.~(\ref{sm:EELS}) and (\ref{sm:GammaRRproperty}), we obtain
\begin{align}\label{sm:final}
\frac{d\Gamma(\omega)}{d\qb_\perp}\approx F(q_\perp)\,\Big[\GEELS(\Rb_L,\omega)+\GEELS(\Rb_R,\omega)
+2\,\Ree\Big\{\Gamma(\Rb_L,\Rb_R,\omega)\;\ee^{\ii(\varphi-\qb_\perp\cdot\db)}\Big\}\Big].
\end{align}
This expression consists of an overall function of $\qb_\perp$ that multiplies the sum of the conventional EELS probabilities at the two circle centers and a two-point probability $\Gamma(\Rb_L,\Rb_R,\omega)$, with the latter modulated by a phase factor that contains the interpath phase difference $\varphi$, as well as the product of $\qb_\perp$ and the vector $\db$ linking the two electron-path centers.

The prefactor $F(q_\perp)$ in Eq.~(\ref{sm:final}) is the Airy pattern associated with diffraction by a circular aperture of radius $a$, normalized as $\int d^2\qb_\perp\,F(q_\perp)=\int_0^\infty(dx/x)\,J_1^2(x)=1/2$. Additionally, the integral $\int d^2\qb_\perp\,F(q_\perp)\,\ee^{-\ii\qb_\perp\cdot\db}$ is proportional to the overlap area of two circles of radius $a$ whose centers are separated by a distance $d$, so it vanishes for $d\ge2a$. Reassuringly, the integral of Eq.~(\ref{sm:final}) over $\qb_\perp$ then reduces to $(\Gamma_L+\Gamma_R)/2$ with $\Gamma_j\equiv\GEELS(\Rb_j,\omega)$, in agreement with Eq.~(\ref{sm:total}). We thus conclude that interference redistributes the inelastic signal among different directions of transmission without changing the total probability.

Writing $\Gamma_{LR}\equiv\Gamma(\Rb_L,\Rb_R,\omega)=|\Gamma_{LR}|\,\ee^{\ii\chi}$, Eq.~(\ref{sm:final}) becomes
\begin{align}\label{sm:finalbis}
\frac{d\Gamma(\omega)}{d\qb_\perp}\approx F(q_\perp)\,\big[\Gamma_L+\Gamma_R+2|\Gamma_{LR}|\cos(\varphi+\chi-\qb_\perp\cdot\db)\big],
\end{align}
which describes fringes oriented perpendicularly to $\db$ and having a period $2\pi/d$ in $\qb_\perp$ (i.e., $\lambda_{\rm e}/d$ in deflection angle, where $\lambda_{\rm e}=2\pi/q_i$ is the electron wavelength). For the experimental separation $d\approx110$~nm and electron wavelength $\lambda_{\rm e}\approx2.5$~pm, the angular fringe period is $\Delta\theta=\lambda_{\rm e}/d\approx23~\mu$rad. These fringes are superimposed on the Airy pattern, the central disk of which ($q_\perp a<3.83$) contains $\approx1.22\,d/a$ of them, and they are rigidly displaced when varying $\varphi$. The visibility of the fringes is given by
\begin{align}\label{sm:visibility}
V=\frac{2\,|\Gamma_{LR}|}{\Gamma_L+\Gamma_R}\le1,
\end{align}
where the inequality follows from the fact that Eq.~(\ref{sm:dGdqG}) is nonnegative for any choice of $\psi_{i\perp}$, so $\Gamma(\Rb,\Rb',\omega)$ is a positive-semidefinite kernel, and consequently, we have $|\Gamma_{LR}|^2\le\Gamma_L\Gamma_R$. Full visibility with $\chi=0$ is obtained for $\Gamma_{LR}=\Gamma_L=\Gamma_R$ (i.e., when the two paths create the same excitations with equal amplitudes), in which case Eq.~(\ref{sm:finalbis}) reduces to $\Gamma_L$ times the pattern $2F(q_\perp)\,[1+\cos(\varphi-\qb_\perp\cdot\db)]=|\int d^2\Rb\,\psi_{i\perp}(\Rb)\,\ee^{-\ii\qb_\perp\cdot\Rb}|^2/4\pi^2$ produced by electrons that do not interact with the sample. In contrast, the fringes are washed out for $\Gamma_{LR}=0$ (i.e., when the two paths excite different sample modes, thus preserving which-way information). Upon examination of Eq.~(\ref{sm:Gtwo}), we find that $\Gamma_{LR}$ is real (i.e., $\chi=0$ or $\pi$) for samples that possess a mirror plane normal to the beam.

We remark that Eq.~(\ref{sm:finalbis}) is valid if the circles are sufficiently small as to dismiss the variation of $\Gamma(\Rb,\Rb',\omega)$ over lateral distances $\sim a$ (i.e., $a$ needs to be small compared with the separations between the paths and the specimen, and the lateral extension $\sim v/\omega$ of the electromagnetic field accompanying the electron). These conditions are expected to hold for sufficiently narrow beams passing outside the specimen. For the present experimental geometry, the approximation provides a qualitative description of the interference patterns. Quantitative predictions require retaining the full transverse integrals in Eq.~(\ref{sm:dGdqG}). Additional attenuation or elastic scattering may also affect the measured patterns.

\section{Symmetry constraints on the interference phase}\label{app:symmetry}\label{sm:symmetry}

We consider samples that are invariant under an operation $\rb\rightarrow S\rb=(s_xx,s_yy,s_zz)$ with $s_x,s_y,s_z=\pm1$, taking the origin of lateral coordinates at the midpoint between the two paths and the positive $x$ direction from path $L$ to path $R$ [i.e., $\Rb_R=-\Rb_L=(d/2)\,\xx$, so that $\db=d\,\xx$]. A single negative coefficient describes a mirror plane that contains the two paths ($s_y=-1$), bisects them ($s_x=-1$, corresponding to a rotation of the former plane by $90^\circ$ around the beam direction), or is normal to the beam ($s_z=-1$), whereas two negative coefficients describe a rotation of $180^\circ$ around one of the Cartesian axes, and inversion symmetry is obtained for $s_x=s_y=s_z=-1$. The Green tensor then satisfies $G(S\rb,S\rb',\omega)=S\cdot G(\rb,\rb',\omega)\cdot S$, so $G_{zz}$ is invariant. Using Eq.~(\ref{sm:Gtwo}), we can relate the two-point loss kernel for electron trajectories at the transformed transverse positions to that at the original positions as
\begin{align}\label{sm:symG}
\Gamma(S_\perp\Rb,S_\perp\Rb',\omega)=\left\{\begin{array}{ll}
\Gamma(\Rb,\Rb',\omega), &\quad s_z=1, \\
\Gamma^*(\Rb,\Rb',\omega), &\quad s_z=-1,
\end{array}\right.
\end{align}
where $S_\perp\Rb=(s_xx,s_yy)$.

In the narrow-beam limit, we apply Eq.~(\ref{sm:symG}) to $\Rb_L$ and $\Rb_R$, which are exchanged by operations with $s_x=-1$. We find $\Gamma_L=\Gamma_R$ for $s_x=-1$ and a real $\Gamma_{LR}$ (i.e., $\chi=0$ or $\pi$) for $s_xs_z=-1$. Therefore, a mirror plane containing the two paths does not impose any condition on the quantities entering Eq.~(\ref{sm:finalbis}); a mirror plane bisecting the two paths leads to $\Gamma_L=\Gamma_R$ and $\chi=0$ or $\pi$; and inversion symmetry only requires $\Gamma_L=\Gamma_R$.

For an arbitrary beam radius $a$, the transformation $S_\perp$ exchanges the two electron paths when $s_x=-1$, thus reversing their relative phase $\varphi$ (apart from a global phase). Combining this property with Eq.~(\ref{sm:symG}) and the Hermiticity of $\Gamma$ [Eq.~(\ref{sm:GammaRRproperty})], and defining $P_\varphi(\qb_\perp)=d\Gamma(\omega)/d\qb_\perp$ as a function of $\qb_\perp=(q_x,q_y)$ and $\varphi$, we find
\begin{align}\label{sm:symP}
P_\varphi(s_xs_zq_x,s_ys_zq_y)=P_{s_xs_z\varphi}(q_x,q_y).
\end{align}
The derivations of Eqs.~(\ref{sm:symG}) and (\ref{sm:symP}), including the underlying Green-tensor symmetry, are presented in Appendix~\ref{app:spatial}. For a mirror plane containing both electron paths, the angular distribution is symmetric under $q_y\rightarrow-q_y$. A mirror plane bisecting the paths (parallel to the beam direction) produces the relation $P_\varphi(-q_x,q_y)=P_{-\varphi}(q_x,q_y)$. Instead, a mirror plane normal to the beam leads to $P_\varphi(-\qb_\perp)=P_{-\varphi}(\qb_\perp)$. Finally, inversion symmetry imposes no additional constraint on the angular distribution. These properties reflect the symmetry of the sample modes.

Inserting Eq.~(\ref{sm:identity}) into Eq.~(\ref{sm:Gtwo}), we find
\begin{align}\label{sm:Gmodes}
\Gamma(\Rb,\Rb',\omega)=\sum_n\beta_n^*(\Rb)\,\beta_n(\Rb')\;\delta(\omega-\omega_{n0}),\qquad\qquad
\beta_n(\Rb)=\frac{e}{\hbar c}\int dz\;\ee^{\ii\omega z/v}\,\bra{n}\Ah_z(\Rb,z)\ket{0},
\end{align}
so each mode $n$ contributes to $\Gamma_j$ with a term $\propto|\beta_n(\Rb_j)|^2$ and to $\Gamma_{LR}$ with a term $\propto\beta_n^*(\Rb_L)\,\beta_n(\Rb_R)$. For a time-reversal-invariant system, the excitation states can be chosen with well-defined parity $p_n=\pm1$ under $S$ and real electric-field transition matrix elements. Therefore the transition matrix elements $A_n(\rb)=\bra{n}\Ah_z(\rb)\ket{0}$ satisfy $A_n(S_\perp\Rb,s_z z)=p_n s_z A_n(\Rb,z)$. Using this in Eq.~(\ref{sm:Gmodes}), we obtain
\begin{align}\label{sm:symbeta}
\beta_n(S_\perp\Rb)=\left\{\begin{array}{ll}
p_n\,\beta_n(\Rb), &\quad s_z=1, \\
p_n\,\beta_n^*(\Rb), &\quad s_z=-1,
\end{array}\right.
\end{align}
where the second line on the right-hand side (for $s_z=-1$) is obtained by noticing that the vector potential is odd under time reversal, so $A_n(\rb)$ is purely imaginary [i.e., $A_n^*(\rb)=-A_n(\rb)$], and we can change $z\rightarrow-z$ in Eq.~(\ref{sm:Gmodes}) and use $A_n^*=-A_n$. The longitudinal coordinate $z$ is measured relative to the symmetry plane or center in this case. For a mirror plane containing the two paths, odd modes do not couple to the electron [$\beta_n(\Rb_j)=0$]. For a mirror plane bisecting the two paths, we have $\beta_n(\Rb_R)=p_n\,\beta_n(\Rb_L)$, and therefore,
\begin{align}\label{sm:evenodd}
\Gamma_L=\Gamma_R=\Gamma_++\Gamma_-,\qquad\qquad\Gamma_{LR}=\Gamma_+-\Gamma_-,
\end{align}
where $\Gamma_+$ and $\Gamma_-$ are the contributions of even and odd modes to $\Gamma_L$. Even modes thus produce fringes at the same positions as electrons that do not interact with the sample ($\chi=0$), whereas the fringes associated with odd modes are displaced by half a period ($\chi=\pi$), as observed for the dipolar plasmon of a gold nanoparticle~\cite{JTG2022}, and the visibility becomes $V=|\Gamma_+-\Gamma_-|/(\Gamma_++\Gamma_-)$. In addition, for arbitrary $a$, odd (even) modes do not contribute to Eq.~(\ref{sm:dGdqG}) at $q_x=0$ when $\varphi=0$ ($\varphi=\pi$).  For a mirror plane normal to the beam, Eq.~(\ref{sm:symbeta}) implies that $\beta_n(\Rb)$ is real for even modes [$p_n=+1$, $A_n(\mathbf R,-z)=-A_n(\mathbf R,z)$] and purely imaginary for odd modes [$p_n=-1$, $A_n(\mathbf R,-z)=A_n(\mathbf R,z)$]. Consequently, each mode contributes a real term $\beta_n^*(\Rb_L)\beta_n(\Rb_R)$ to $\Gamma_{LR}$, although its sign is not fixed because this symmetry does not exchange the two electron paths. Finally, for inversion symmetry, we have $\beta_n(\Rb_R)=p_n\,\beta_n^*(\Rb_L)$, so each mode contributes to $\Gamma_{LR}$ with the same magnitude as to $\Gamma_L=\Gamma_R$ (i.e., an individual mode produces fringes with unit visibility), but with a mode-dependent phase.

\section{Microscopic derivation of the angle-resolved loss probability [Eq.~(\ref{sm:dGdq})]}\label{sm:appendixA}\label{app:micro}

We present a detailed derivation of Eq.~(\ref{sm:dGdq}) following the procedure introduced in Ref.~\cite{GD2021}. The electron--specimen system is initially prepared in the state $\ket{\psi_i}\otimes\ket{0}$, where $\ket{0}$ is the ground state of the specimen, and we consider transitions to final states $\ket{q_f\qb_\perp}\otimes\ket{n}$, in which the electron is transmitted with longitudinal and transverse wave vectors $q_f$ and $\qb_\perp$, while the specimen is left in an excited state $\ket{n}$. More precisely, the incident and final electron states are described by the wave functions $\braket{\rb|\psi_i}=\psi_i(\rb)$ and $\braket{\rb|q_f\qb_\perp}=\psi_f(\rb)$ given in Eqs.~(\ref{sm:wf}), whereas $\ket{n}$ runs over eigenstates of the light+matter Hamiltonian in the absence of the electron, with energies $\hbar\omega_n$ satisfying $\omega_n>\omega_0$ for $n\neq0$.

The electron couples to the electromagnetic field through the interaction Hamiltonian $\Hh_1=-(1/c)\int d^3\rb'\,\hat{\jb}(\rb')\cdot\hat{\Ab}(\rb')$, where $\hat{\jb}(\rb)$ is the electron current operator and $\hat{\Ab}(\rb)$ is the vector potential operator in a gauge in which the scalar potential vanishes. In the linearized-minimal-coupling and nonrecoil approximations, this Hamiltonian reduces to~\cite{DKG2019,GD2021}
\begin{align}\label{sm:H1}
\Hh_1(\rb)=\frac{ev}{c}\,\Ah_z(\rb)
\end{align}
in the electron position representation, where the electron velocity is approximated by a constant vector $\vb=v\zz$ throughout the interaction. Working within first-order perturbation theory, Fermi's golden rule yields the transition rate
\begin{align}\label{sm:goldenrule}
\frac{d\Gamma_{fi}}{dt}=\frac{2\pi}{\hbar^2}\sum_n\big|\bra{q_f\qb_\perp,n}\Hh_1\ket{\psi_i,0}\big|^2\;\delta(\omega_n+\varepsilon_f-\omega_0-\varepsilon_i)
\end{align}
from the initial electron state $i$ to the final electron state $f$, summed over specimen excitations. Here, the $\delta$ function accounts for energy conservation. Using Eqs.~(\ref{sm:wf}) and (\ref{sm:H1}), the transition matrix element in Eq.~(\ref{sm:goldenrule}) becomes
\begin{align}\nonumber
\bra{q_f\qb_\perp,n}\Hh_1\ket{\psi_i,0}&=\frac{ev}{c}\int d^3\rb\;\psi_f^*(\rb)\,\psi_i(\rb)\,\bra{n}\Ah_z(\rb)\ket{0}
\\\nonumber
&=\frac{ev}{cL\sqrt{A}}\int d^3\rb\;\psi_{i\perp}(\Rb)\;\ee^{\ii(q_i-q_f)z}\,\ee^{-\ii\qb_\perp\cdot\Rb}\,\bra{n}\Ah_z(\rb)\ket{0}.
\end{align}
The nonrecoil approximation leads to $\varepsilon_i-\varepsilon_f\approx(q_i-q_f)v$, and we introduce the excitation frequencies $\omega_{n0}=\omega_n-\omega_0>0$, so the $\delta$ function in Eq.~(\ref{sm:goldenrule}) can be written as $\int_0^\infty d\omega\;\delta[\omega-(q_i-q_f)v]\,\delta(\omega-\omega_{n0})$. Then, expanding the squared modulus in Eq.~(\ref{sm:goldenrule}) and using the hermiticity of $\hat{\Ab}(\rb)$, we find
\begin{align}\label{sm:rateA}
\frac{d\Gamma_{fi}}{dt}=\;&\frac{2\pi}{\hbar^2}\left(\frac{ev}{c}\right)^2\frac{1}{L^2A}\int_0^\infty\!\!d\omega\;\delta[\omega-(q_i-q_f)v]\int d^3\rb\!\int d^3\rb'\;\psi_{i\perp}(\Rb')\,\psi_{i\perp}^*(\Rb)\;\ee^{\ii(q_i-q_f)(z'-z)}\,\ee^{\ii\qb_\perp\cdot(\Rb-\Rb')}
\\\nonumber
&\times\sum_n\bra{0}\Ah_z(\rb)\ket{n}\bra{n}\Ah_z(\rb')\ket{0}\;\delta(\omega-\omega_{n0}).
\end{align}
The sum over excited states in Eq.~(\ref{sm:rateA}) can be expressed in terms of the electromagnetic Green tensor by using the identity~\cite{GD2021}
\begin{align}\label{sm:identity}
\sum_n\bra{0}\Ah_z(\rb)\ket{n}\bra{n}\Ah_z(\rb')\ket{0}\;\delta(\omega-\omega_{n0})=-4\hbar c^2\,\Imm\{G_{zz}(\rb,\rb',\omega)\},
\end{align}
which is valid for reciprocal materials held at zero temperature, with $n=0$ referring to the ground state (see Eq.~(39) of Ref.~\cite{GD2021}). This identity is obtained by writing the retarded Green tensor associated with the vector potential operator in terms of the left-hand side of Eq.~(\ref{sm:identity}) through a spectral representation~\cite{BT1962}, noticing that this tensor can be shown~\cite{AGD1965} to coincide with the electromagnetic Green tensor $G(\rb,\rb',\omega)$ when the response of the specimen is described through a local, frequency-dependent permittivity, and invoking time-reversal symmetry~\cite{S1994} to conclude that the noted sum is real,  so that it is directly given by the imaginary part of the spectral representation~\cite{BT1962,AGD1965}.

We now sum over final electron states by means of the prescriptions $\sum_{q_f}\rightarrow(L/2\pi)\int dq_f$ for the longitudinal wave vector and $\sum_{\qb_\perp}\rightarrow(A/4\pi^2)\int d^2\qb_\perp$ for the transverse wave vector, so the total transition rate becomes
\begin{align}\label{sm:sumf}
\sum_f\frac{d\Gamma_{fi}}{dt}=\frac{LA}{(2\pi)^3}\int dq_f\int d^2\qb_\perp\;\frac{d\Gamma_{fi}}{dt}=\int_0^\infty d\omega\int d^2\qb_\perp\;\frac{d\Gamma(\omega)}{dt\,d\qb_\perp},
\end{align}
where the rightmost expression defines the rate $d\Gamma(\omega)/dt\,d\qb_\perp$ per unit of frequency and lateral wave vector. Now, the $q_f$ integral is performed by using the first $\delta$ function in Eq.~(\ref{sm:rateA}), producing a factor $1/v$ and setting $q_i-q_f=\omega/v$ in the exponential. Finally, we multiply by the interaction time $L/v$ to transform the rate into a probability:
\begin{align}\label{sm:time}
\frac{d\Gamma(\omega)}{d\qb_\perp}=\frac{L}{v}\;\frac{d\Gamma(\omega)}{dt\,d\qb_\perp}.
\end{align}
Combining Eqs.~(\ref{sm:rateA})--(\ref{sm:time}), we readily obtain Eq.~(\ref{sm:dGdq}).

\section{Derivation of the spatial-symmetry relations}\label{app:spatial}\label{sm:appendixB}

We derive Eqs.~(\ref{sm:symG}) and (\ref{sm:symP}) for a sample invariant under $S={\rm diag}(s_x,s_y,s_z)$, with $s_j=\pm1$ and $S_\perp={\rm diag}(s_x,s_y)$. For a vector field $\Fb_S(\rb)=S\cdot\Fb(S\rb)$, the chain rule gives $\nabla\times\Fb_S=(\det\{S\})\,S\cdot[\nabla\times\Fb](S\rb)$, and therefore $\nabla\times\nabla\times\Fb_S=S\cdot[\nabla\times\nabla\times\Fb](S\rb)$. The Maxwell operator is consequently invariant if the full electromagnetic structure has symmetry $S$. Uniqueness of its retarded Green tensor then implies $G(S\rb,S\rb',\omega)=S\cdot G(\rb,\rb',\omega)\cdot S$, and hence $G_{zz}(S\rb,S\rb',\omega)=G_{zz}(\rb,\rb',\omega)$ because $s_z^2=1$.

To obtain Eq.~(\ref{sm:symG}), we use Eq.~(\ref{sm:Gtwo}) at the transverse positions $S_\perp\Rb$ and $S_\perp\Rb'$, followed by the substitutions $z\rightarrow s_z z$ and $z'\rightarrow s_z z'$. The integration ranges and $\Imm\{-G_{zz}\}$ are unchanged, whereas the longitudinal phase factor becomes $\ee^{-\ii s_z\omega(z-z')/v}$. This reproduces $\Gamma(\Rb,\Rb',\omega)$ for $s_z=1$ and its complex conjugate for $s_z=-1$, proving Eq.~(\ref{sm:symG}). In particular, exchanging the path centers when $s_x=-1$ gives $\Gamma_L=\Gamma_R$, and using also $\Gamma(\Rb',\Rb,\omega)=\Gamma^*(\Rb,\Rb',\omega)$, we find that $\Gamma_{LR}$ is real when $s_xs_z=-1$.

For Eq.~(\ref{sm:symP}), we write the transverse wave function of Eq.~(\ref{sm:twobeams}) as $\psi_\varphi(\Rb)\propto f_L(\Rb)+\ee^{\ii\varphi}f_R(\Rb)$, where the circular profiles $f_j(\Rb)=\Theta(a-|\Rb-\Rb_j|)$ are real. Since $S_\perp$ exchanges these profiles for $s_x=-1$ and leaves them individually unchanged for $s_x=1$, we have
\begin{align}\label{sm:app_wave_sym}
\psi_\varphi(S_\perp\Rb)=\ee^{\ii(1-s_x)\varphi/2}\psi_{s_x\varphi}(\Rb),\qquad
\psi_\varphi^*(\Rb)=\psi_{-\varphi}(\Rb).
\end{align}
Defining $P_\varphi(\qb_\perp)=d\Gamma(\omega)/d\qb_\perp$, substituting $\Rb=S_\perp{\bf U}$ and $\Rb'=S_\perp{\bf U}'$ into Eq.~(\ref{sm:dGdqG}), and using Eqs.~(\ref{sm:symG}) and (\ref{sm:app_wave_sym}), we obtain
\begin{align}\label{sm:app_P_sym}
P_\varphi(S_\perp\qb_\perp)=
\begin{cases}
P_{s_x\varphi}(\qb_\perp),&s_z=1,\\
P_{-s_x\varphi}(-\qb_\perp),&s_z=-1.
\end{cases}
\end{align}
In the second line, we also use the Hermiticity of $\Gamma$ [Eq.~(\ref{sm:GammaRRproperty})] and exchange the dummy variables ${\bf U}$ and ${\bf U}'$. Replacing $\qb_\perp$ by $-\qb_\perp$ in that line yields Eq.~(\ref{sm:symP}). In particular, a mirror containing the paths gives $P_\varphi(q_x,-q_y)=P_\varphi(q_x,q_y)$, a mirror bisecting them gives $P_\varphi(-q_x,q_y)=P_{-\varphi}(q_x,q_y)$, and a mirror normal to the beam gives $P_\varphi(-\qb_\perp)=P_{-\varphi}(\qb_\perp)$. Inversion gives only an identity and imposes no additional constraint on $P_\varphi$.
\\


%

\end{document}